\documentclass[journal, doublecolumn]{IEEEtran}
\usepackage{amssymb}
\usepackage{amsthm}
\usepackage{graphicx}
\usepackage{algorithm}
\usepackage{algorithmic}
\usepackage{cite}
\usepackage{bm}
\usepackage{float}
\usepackage{stfloats}
\usepackage{multirow}
\usepackage{color}
\usepackage{caption}
\usepackage{subcaption}
\usepackage{epstopdf}
\usepackage{hyperref}
\usepackage{fixltx2e}
\usepackage{longtable}
\usepackage{diagbox}
\usepackage{changepage}
\usepackage{amsmath, amsfonts}
\usepackage{dsfont}
\usepackage{makecell}
\usepackage{optidef}
\usepackage{booktabs}
\usepackage{tabularx}
\usepackage{tabularx}
\usepackage{booktabs}
\usepackage{ragged2e}

\theoremstyle{definition}

\theoremstyle{remark}

\theoremstyle{plain}

\begin{document}
\title{Pinching-Antenna Systems: NOMA and OMA}
\author{Yanyu~Cheng,~\IEEEmembership{Senior Member,~IEEE},
        Yifan~Zhou,
        Liqin~Hu,
        and Kah~Chan~Teh\textcolor{blue}{,}~\IEEEmembership{Senior Member,~IEEE}

\thanks{
Yanyu Cheng and Kah~Chan~Teh are with the School of Electrical and Electronic Engineering, Nanyang Technological University, Singapore 639798 (e-mail: ycheng022@e.ntu.edu.sg, ekcteh@ntu.edu.sg).

Yifan Zhou and Liqin~Hu are with the School of Cyberspace, Hangzhou Dianzi University, Hangzhou 310018, China (email: 242270072@hdu.edu.cn, huliqin@hdu.edu.cn).
}
}

\maketitle

\IEEEpubidadjcol

\maketitle

\begin{abstract}                                             
For pinching antenna (PA) systems, which can mitigate propagation challenges caused by obstacles, it remains unclear whether non-orthogonal multiple access (NOMA) or orthogonal multiple access (OMA) performs better in multi-user scenarios. This work provides a systematic study on integrating NOMA and OMA with PA systems across three fundamental architectures. For the single-waveguide single-PA architecture, we demonstrate that OMA achieves a higher sum rate in a single room at low signal-to-noise ratio  
(SNR), while NOMA becomes superior at high SNR. In multi-room environments, OMA maintains its advantage across the entire SNR range.                                           
In the single-waveguide multiple-PA architecture, the same trend is observed: OMA is preferable at low SNR and in multi-room layouts, whereas NOMA wins in single rooms at high SNR. For the generalized multiple-waveguide multiple-PA architecture, we explore its integration with precoding schemes, demonstrating that OMA outperforms NOMA at low SNR, while NOMA enhances spectral efficiency at high SNR under both beamformer- and cluster-based structures.               These results reveal that selection in PA systems is governed by the competition among reconfiguration gain and spatial multiplexing gain.     
Finally, we outline key challenges and future research directions for advancing PA systems towards practical 6G applications.                                                \end{abstract}


\IEEEpeerreviewmaketitle

\section{Introduction}
Shannon’s theorem has long guided efforts to approach channel capacity, yet future wireless systems demand fiber-like performance, adaptability, and cost efficiency. However, the static network topology of traditional cellular architectures, which rely on fixed base stations, fundamentally conflicts with the dynamic nature of users and complex environments, resulting in signals suffering from unreliable reflections and blockages. Flexible antennas, as one of the key technologies driving the development of the Internet-of-Things (IoT) field\cite{kirtania2020flexible}, are highly adaptable, lightweight wireless communication components that can be integrated into flexible surfaces. 
They can adapt to dynamic environments while maintaining communication performance, whereas reconfigurable intelligent surfaces provide additional channel control at the cost of increased complexity and deployment overhead. 
This has led us to consider a fundamental question: fundamentally reconstructing the wireless propagation environment itself, i.e., transforming the physical layout of antennas into communication parameters that can be optimized and dynamically adjusted on demand.

In this context, pinching antenna (PA)  emerges as a new solution. The core idea of PA system is to use low-cost, passive or semi-active pinch elements to selectively and flexibly pinch or leak radio frequency signals from wired carriers, such as dielectric waveguides, deployed throughout the environment\cite{yang2025pinching} \cite{ding2025flexible}. This creates sparsely distributed miniature antenna arrays near users. This paradigm achieves three advantages: first, it shifts from passively combating multipath to actively creating line-of-sight (LoS) links, dynamically generating antenna apertures near users to establish stable, high capacity direct connections. Second, it grants the network topology ultimate flexibility, turning antennas into resources that can be remotely activated or deactivated, enabling true user centric and adaptive coverage. Finally, it strikes an excellent balance between scalability and cost efficiency\cite{kirtania2020flexible}. The simple pinch elements, combined with waveguides that serve dual purposes of signal transmission, power delivery, and synchronization, offer a low-cost pathway to ultra-large-scale antenna arrays.

With the scarcity of spectrum resources and the growing popularity of bandwidth intensive multimedia applications, the demand for highly efficient wireless transmission has become increasingly urgent, making multiple access (MA) critically important. MA techniques can generally be classified into orthogonal multiple access (OMA) and non-orthogonal multiple access (NOMA), depending on whether resources are reused\cite{reddy2021analytical}. 
In traditional communication systems, NOMA can achieve higher spectral efficiency than OMA when users have sufficiently distinct channel gains and ideal successive interference cancellation (SIC) is available. However, in PA system, due to the power splitting among PAs in single-waveguide multiple-pinching scenarios, it is uncertain which technology offers better performance.
Experiments and comparisons are still needed to obtain supporting data.

In PA systems, the preferred multiple-access scheme depends on the competition among PA reconfiguration gain, power-sharing loss under a shared RF chain, and spatial multiplexing gain, rather than on channel statistics alone.
As we know, there are three main structures for PA systems, namely single-waveguide single-PA (SWSP), single-waveguide multiple-PA (SWMP), and multiple-waveguide multiple-PA (MWMP). To better compare the integration performance of NOMA and OMA with PA system, we conducted a detailed comparison of these three structures.
The contributions can be summarized as follows.
\begin{itemize}
    \item
    In the SWSP architecture, OMA outperforms NOMA in single rooms at low signal-to-noise ratio (SNR) and across all SNRs in multi-room environments, while NOMA achieves a higher sum rate in single rooms at high SNR. This behavior results from the trade-off between TDMA's reconfiguration gain and NOMA's full-time transmission gain after SIC.
    \item
    In the SWMP architecture, the single RF chain constraint leads to scenario-specific performance. OMA is preferable in multi-room layouts and in single rooms at low SNR, whereas NOMA becomes beneficial in single rooms at high SNR, where the SIC gain outweighs the power-sharing loss.
    \item 
    In the MWMP architecture, NOMA and OMA are evaluated under both beamformer-based and cluster-based precoding schemes. In the beamformer-based mode, OMA outperforms NOMA at low SNR, while NOMA surpasses OMA at high SNR through multiplexing gains enabled by SIC. In the cluster-based mode with cluster-level zero‑forcing (ZF), TDMA achieves a slightly higher cluster sum rate than NOMA at low SNR, but the two curves cross at high SNR, beyond which NOMA consistently outperforms TDMA.
    \item 
    Key open challenges include joint antenna and resource optimization, robust channel estimation, low loss waveguide design, and interference management in complex multi-waveguide deployments. Seamless integration with emerging 6G networks represents another critical direction for future research.
\end{itemize}

\begin{figure*}[!b]
    \centering
    \includegraphics[height=0.25\textheight]{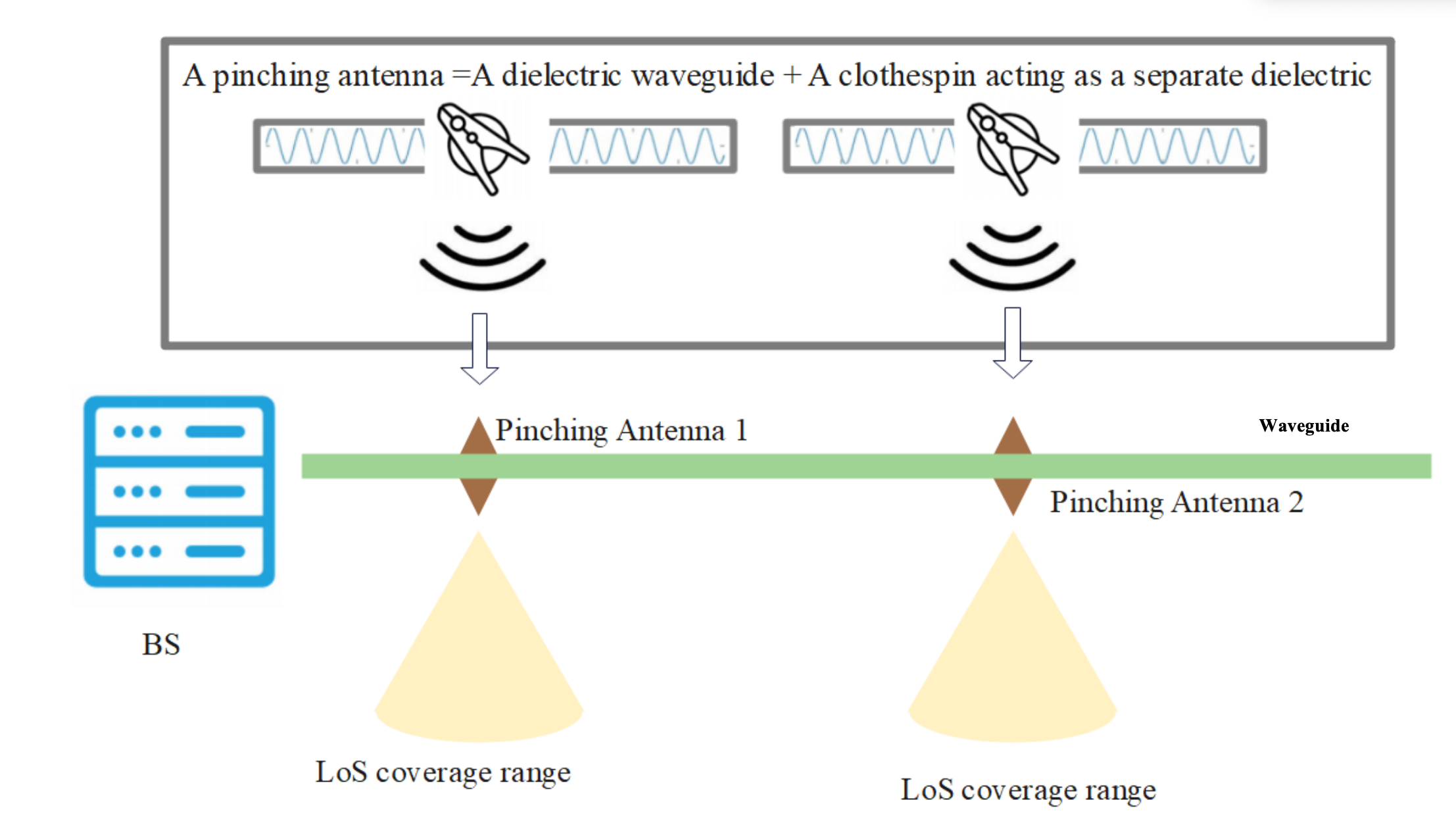}
    \caption{Illustration of a PA system.}
    \label{fig:PASS structure}
\end{figure*}
\section{Fundamentals of Pinching-Antenna Systems and NOMA}
\subsection{Pinching-Antenna Systems}

PA system, a promising flexible antenna technology for 6G, offers capabilities such as large-scale antenna reconfiguration, and near-field benefits. First systematically proposed by NTT DOCOMO \cite{suzuki2022pinching}, PA system can emit radio waves from any location, rapidly adapting communication areas to different scenarios and environments.

To understand how a PA system works, consider a waveguide based flexible antenna, as shown in Fig. \ref{fig:PASS structure}, using a single waveguide and two PAs as an example. The signal passes through two stages \cite{liu2025pinching}: the first is a guided mode, where electromagnetic (EM) waves from the base station are fed into the waveguide and propagate along its length. The second category is free space radiation, where the signal travels through free space to the receiver. The transition between these two modes requires mode conversion, which is achieved in a PA system using a leaky waveguide that radiates the signal along its length.
A waveguide is a tubular structure that propagates EM waves. Due to its material properties, the waveguide shortens the wavelength compared to free space. A PA, constructed from different dielectric materials, allows part of the EM waves to be coupled into the dielectric pinch\cite{suzuki2022pinching}. This coupling phenomenon enables the waves to be radiated into free space.

Considering the above unique physical principle, the key advantage of PA system can be summarized as follows.
The key advantage of the PA system lies in its efficient design, which mitigates path-loss issues in flexible antennas. By leveraging the flexible deployment of the pinching antenna, the PA system enables stable LoS communication links. In cases of NLOS due to obstacles, the pinching can be repositioned or moved directly above the receiver, improving both communication quality and energy efficiency\cite{wang2025modeling}. Then, the antenna radiation field is divided into near field and far field region. A recognized near-field boundary is called Rayleigh distance. According to \cite{liu2024near}, the Rayleigh distance can be mathematically expressed as $2\mathrm{D}^2/\lambda$ with $\mathrm{D}$ and $\lambda$ being aperture size of antenna and wavelength of EM wave, respectively. The PA system's aperture size enables large near-field, and the users included in it can use some features of near field, such as beamforming at the user location, and higher spatial degrees of freedom.

These performance advantages are driving continuous in-depth research into the properties of PA system, with the aim of improving system speed and user experience. We can also integrate the system with MA technology, explore suitable forms of collaboration, and unlock the full performance potential of unlimited communications.

\subsection{Multiple Access}
MA techniques are broadly classified into OMA based on mutually orthogonal resource allocation and NOMA that enhances spectral efficiency through superposition coding and SIC\cite{cai2017modulation}.

Among OMA techniques, time division multiple access divides time resources into discrete time slots and assigns different slots to different users. Each user exclusively occupies the full frequency band during its assigned slot, thereby avoiding multi-user interference through time domain orthogonality.
NOMA enables multiple users to simultaneously access the same time frequency resource by exploiting power domain multiplexing. It allocates transmission power according to users' channel state information (CSI), which improves fairness by enhancing the performance of cell edge users while preventing strong channel users from dominating radio resources. At the receiver, SIC is employed to successively decode and remove interfering signals to recover the desired information.

For PA systems, which can mitigate propagation challenges caused by obstacles, it remains unclear whether NOMA or OMA provides superior performance in multi-user scenarios. Therefore, this work conducts a systematic performance analysis under various PA architectures and deployment conditions.

\begin{figure*}[htbp]
    \centering
    \includegraphics[width=0.9\linewidth]{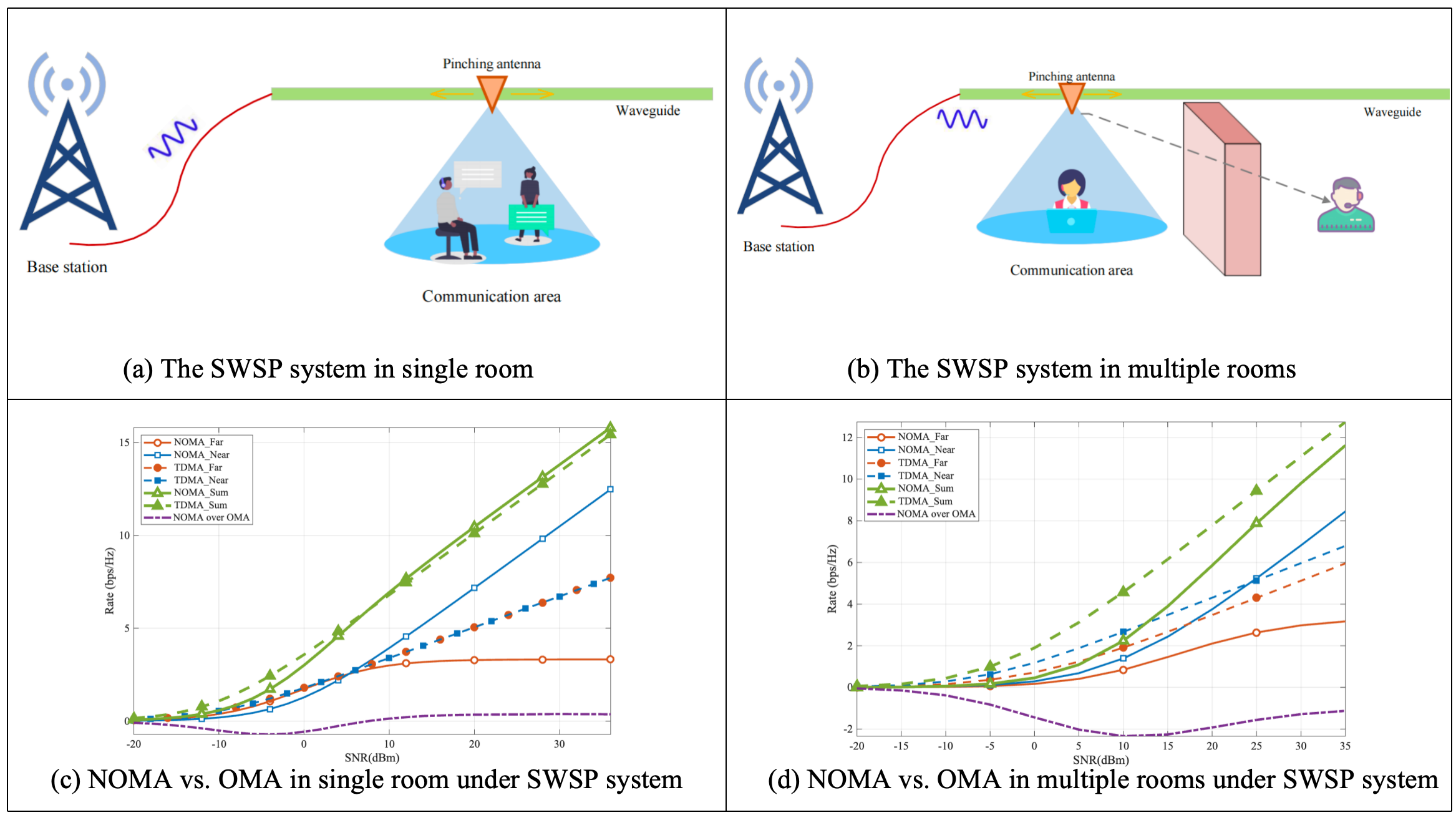}
    \caption{Performance Comparison Between OMA and NOMA in SWSP Systems Under Single-Room and Multi-Room Scenarios.}
    \label{fig:SWSP}
\end{figure*}

\section{Single-Waveguide Single-PA (SWSP)}
The SWSP architecture is the simplest structure in the PA systems family. It consists of a single waveguide equipped with one movable PA that can dynamically adjust its position along the waveguide\cite{ouyang2025array}. Performance analyses have demonstrated that SWSP can achieve superior traversal efficiency and high achievable rates, approaching the theoretical lower bound of path loss by exploiting user height differences and spatial distribution width. These properties make SWSP highly effective in mitigating LoS blocking as the distance between the PA and the user decreases. Despite these advantages, current research on SWSP remains in its early stages. Most existing studies focus on single user scenarios, where the optimal antenna position can be easily determined, typically placing the antenna closest to the user. 

In multi-user environments, the optimization of antenna placement becomes significantly more complex due to user heterogeneity and spatial contention. To address these challenges, NOMA is introduced into the SWSP system. By enabling simultaneous transmission to multiple users over the same time and frequency resources, NOMA effectively overcomes the limitation of spatial degrees of freedom and enhances the overall transmission rate. Therefore, it is natural for us to assume that NOMA outperforms OMA, yet the results of actual simulations may be somewhat different from what we expected.

\subsection{Single Room}

In the single room setting, a single waveguide with one PA serves two single-antenna users, denoted as $\mathrm{U}_1$ and $\mathrm{U}_2$ in Fig.~\ref{fig:SWSP}(a). A three-dimensional Cartesian coordinate system is established to describe node positions, where the PA moves along the waveguide aligned with the $y$-axis. The position of user $\mathrm{U}_i$ is represented as $[x_i, y_i, 0]$, while the PA is located at $[0, y_p, z_p]$. In this model, we evaluate the achievable rates of the downlink receivers under OMA and NOMA. For OMA with $M$ users sharing the time resource equally, the rate of user $\mathrm{U}_i$ is given by $R_i^{\mathrm{OMA}} = \frac{1}{M} \log_2\left(1+\frac{\alpha P_m}{\sigma^2 d_i^2}\right)$, where $d_i=\sqrt{z_p^2+(y_p-y_i)^2+x_i^2}$ is the distance between $\mathrm{U}_i$ and the PA, $\alpha$ is the path-loss exponent, $P_m$ is the total transmit power, and $\sigma^2$ is the noise variance. For NOMA, the near user $\mathrm{U}_1$ first decodes and cancels the far user $\mathrm{U}_2$'s signal, and then decodes its own message with full power. The post-SIC SINR of $\mathrm{U}_1$ is therefore $\mathrm{SINR}_{1}^{\mathrm{NOMA}} = \frac{a_1 P_m |h_1|^2}{\sigma^2}$, where $a_1$ is the power allocation coefficient of $\mathrm{U}_1$ and $h_1$ is its channel gain. The far user $\mathrm{U}_2$ treats $\mathrm{U}_1$'s signal as interference, and its signal-to-interference-plus-noise ratio (SINR) determines the NOMA rate. 

Unless stated otherwise, $\rho\triangleq P_t/\sigma^2$ denotes the transmit SNR referred to the input of the active PA(s), where $P_t$ is the total transmit power and $\sigma^2=-174+10\log_{10}B+N_f$ dBm is the noise power, with bandwidth $B=100$~MHz and noise figure $N_f=10$~dB. This gives $\sigma^2=-84$~dBm. The received SNR of user $i$ is $\gamma_i=\rho|h_i|^2$, so $\rho$ exceeds the received SNR by the path loss $|h_i|^{-2}$; the values of $80$--$110$~dB appearing in our simulations are therefore transmit-side SNRs rather than received SNRs. To avoid such ambiguity, all rate results are reported against the transmit power $P_t$ in dBm.
The simulation parameters for the SWSP single-room scenario are as follows: carrier frequency $f_c=10$~GHz, waveguide effective refractive index $n_{\mathrm{eff}}=1.5$, 2~users, power allocation $(\alpha_w,\alpha_s)=(0.9,0.1)$, bandwidth $B=100$~MHz, noise figure NF$=10$~dB ($\sigma^2=-84$~dBm), ideal SIC, and $10^3$ Monte Carlo realizations.

The comparison is made under identical hardware constraints: one RF chain and one movable PA. Under NOMA both users are served simultaneously, so the PA rests at a single common position; under TDMA it is repositioned in each slot above the scheduled user, which is the reconfiguration gain that NOMA cannot exploit.
As shown in Fig.~\ref{fig:SWSP}(c), the achievable rate of the near user under NOMA is lower than the user under OMA, and the achievable rate of the far user under NOMA is higher than the user under OMA. Meanwhile, comparing the sum rates between OMA and NOMA, at low SNR, OMA achieves a higher sum rate, while at high SNR, NOMA outperforms OMA. Such simulation results align with the theoretical expectations of NOMA. In the low SNR region, noise dominates: the limited power is insufficient to support the power splitting required by NOMA, while OMA benefits from full power per orthogonal slot and avoids inter-user interference. At high SNR, noise becomes relatively negligible, and the residual multi-user interference becomes the dominant limitation. The SINR of the far user tends to saturate, but the near user, after SIC, regains the full time resource that TDMA loses. Therefore, with both users transmitting simultaneously over the same frequency band, the spectral reuse gain of NOMA becomes prominent, allowing it to surpass OMA.

\subsection{Multiple Rooms}

In practical deployments, SWSP can be extended to cover multiple physically connected rooms. For a single user case, the antenna is positioned directly above the user to establish a LoS link and minimize large-scale path loss. When multiple users located in different rooms need to be served simultaneously, NOMA is adopted to improve resource efficiency and reduce latency. This design enables more effective utilization of available space and hardware, particularly in indoor environments with limited infrastructure.

Recent studies have further explored NOMA-assisted SWSP in multi-rooms scenarios, demonstrating the adaptability and efficiency of PA systems technology in addressing communication challenges \cite{cheng2026performance}. Accordingly, our simulations emphasize the user rates under both OMA and NOMA in LoS and Non-LoS conditions.

In Fig.~\ref{fig:SWSP}(b), both LoS links within a single room and NLoS links across multiple rooms are considered.
In the OMA case, the channel gain is primarily determined by the geometric distance. In contrast, under NOMA, when users are distributed in different rooms, the system needs to serve them simultaneously. For cross-room users, the presence of a Non-LoS link leads to additional path loss and reduced received power. 
The simulation settings of the multi-room scenario differ from those of the single-room case in the following respects. The cross-room link is modelled as Rayleigh fading with path-loss exponent $\alpha=3$, while the LoS link uses $\alpha=2$ is used. All other parameters are as in the single-room case.
As shown in Fig.~\ref{fig:SWSP}(d), within the illustrated SNR range, the sum rate based on TDMA consistently outperforms that based on NOMA. This overall advantage of TDMA stems from the hardware advantages of the PA. In TDMA mode, the PA can dynamically slide along the waveguide to align with the $\mathrm{X}$-coordinate of each user, thereby establishing a LoS link free from inter-user interference. The near user under NOMA also benefits from full-time resource access, but the per-slot reconfiguration gain of TDMA proves more valuable than the SIC gain in multi-room deployments, so OMA remains the preferred choice across the whole SNR range.
This conclusion depends on three modelling conditions: rooms that are physically isolated, so that cross-room interference is negligible; a fixed power allocation; and a waveguide layout long enough for the PA to reach every user. Removing any of them, in particular fixing the PA, removes the reconfiguration gain on which TDMA relies, and the comparison then reverts to the single-room trade-off analysed above.

\begin{figure*}[htbp]
    \centering
    \includegraphics[width=0.9\linewidth]{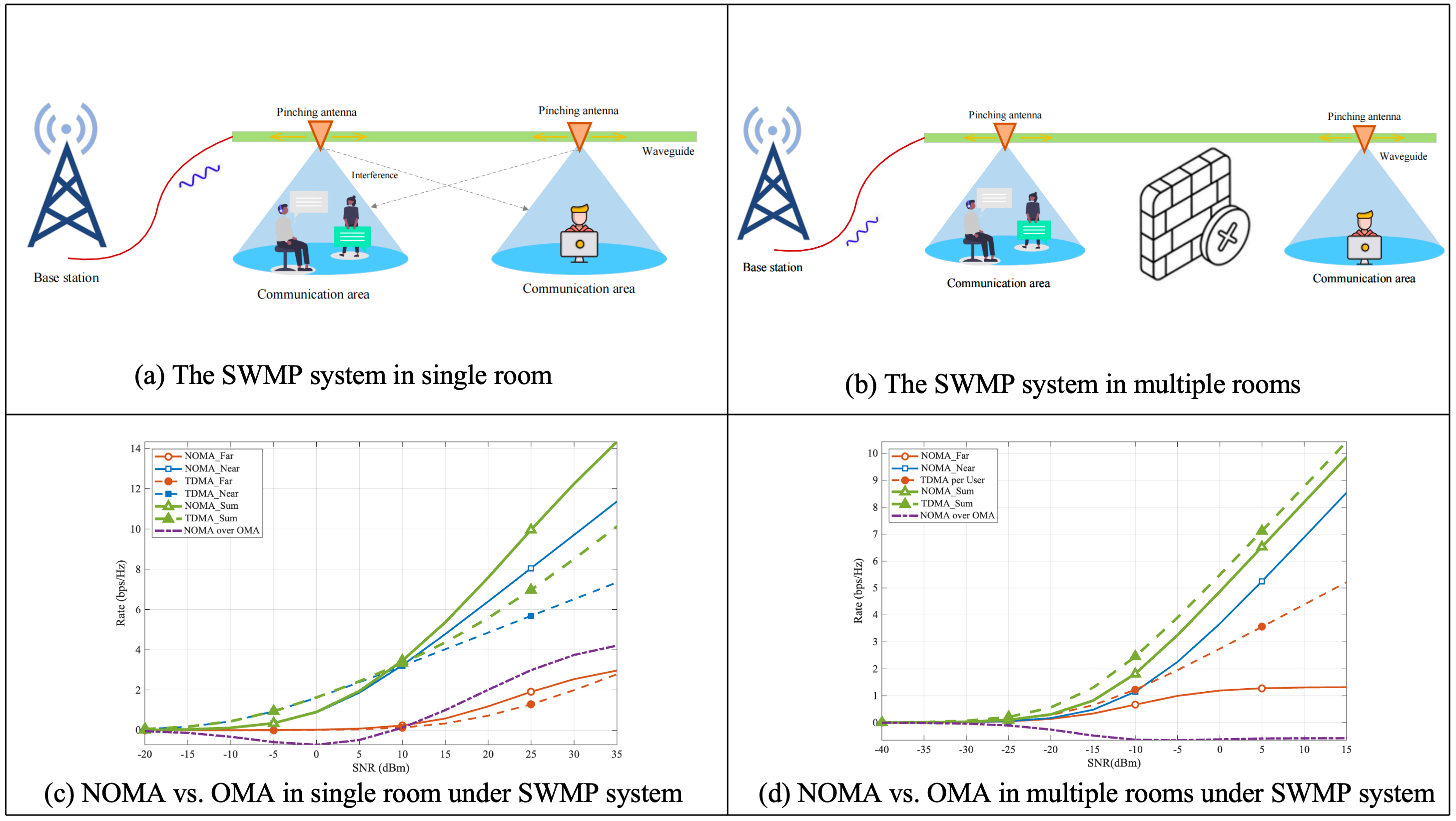}
    \caption{Performance Comparison Between OMA and NOMA in SWMP Systems Under Single-Room and Multi-Room Scenarios.}
    \label{fig:SWMP}
\end{figure*}

\section{Single-Waveguide Multiple-PA (SWMP)}

Among PA system configurations, SWMP represents a medium-complexity architecture that balances flexibility and performance. Compared with SWSP, it offers additional flexibility in both the number and placement of antennas, which can be jointly optimized to enhance overall system performance. Prior studies have analyzed the outage probability and average rate performance of PA system using closed-form derivations\cite{tyrovolas2025performance} and optimized multiple PAs placement for uplink scenarios to achieve significant improvements in sum capacity through asymmetrical, non-uniform layouts. These findings highlight the potential of SWMP in supporting multi-user connectivity with spatially efficient resource utilization.

The SWMP model may resemble conventional multiple-input single-output (MISO) transmission strategies where multiple users are served simultaneously via independent data streams from different antennas, but this similarity does not hold in practice. According to \cite{ding2025flexible}, MISO systems achieve spatial multiplexing by enabling each antenna to transmit an independent signal or by allowing every antenna phase control. In contrast, in PA systems, all PAs radiate the same signal carried along a single waveguide. The signal emitted from the n-th PA is essentially a delayed or phase-shifted version of the signal from the first, caused passively by the difference in physical location. Intuitively, we might assume that NOMA is more suitable than OMA for SWMP scenarios; however, simulation results may differ from our initial expectations. To better illustrate how NOMA and OMA operate in the SWMP system, we analyze two representative application scenarios in detail.

\subsection{Single Room}

Without loss of generality, consider a scenario where a single waveguide is equipped with multiple PAs deployed within a single room. In some studies, the spherical wave channel model is used to characterize the channel vector, as it can accurately capture the geometric properties of the scenario. In this model, each PA is treated as a point source located at the center of a spherical wavefront, and the signals propagate outward toward the receivers. 
Under the SWMP, the system adopts the orthogonal access mode of TDMA. When serving multiple users via multiple movable PAs, these PAs are dynamically and densely deployed near the optimal coupling points of the users on the waveguide. This configuration delivers significant array gain and enhances the received signal power compared with a single antenna, thereby substantially improving the overall system performance. To avoid severe near-field mutual coupling and electromagnetic interference among multiple PAs, the PAs are constrained to maintain spatial separation rather than packing over a single user, even during the TDMA mode.

Compared with other flexible antennas, SWMP has fewer degrees of freedom because it only has a single RF chain. Therefore, to break through the limitation of single user service and achieve multiple user concurrency, resource multiplexing must be performed in other dimensions with the same spatial resources, and NOMA perfectly meets this requirement.
In the modeling of this model, a low-complexity implementation scheme was selected. We place the PA near its paired user each time, and the two users are geographically far apart. This strategy is well integrated with the NOMA principle, as the channel gains of users naturally generate differences, which are ideal conditions for the application of SIC.

For the SWMP single-room scenario, the simulation setup is configured with $f_c=28$~GHz, $n_{\mathrm{eff}}=1.4$, $N=2$ active PAs, and power allocation $(\alpha_w,\alpha_s)=(0.9,0.1)$.
As shown in Figs.~\ref{fig:SWMP}(a) and \ref{fig:SWMP}(c), our model captures the waveguide propagation delay alongside the composite effects of antenna placement and feed phase. Owing to the multi-PA architecture, we adopt the modeling assumption that the total transmit power is equally distributed among all passive PAs. While NOMA forces concurrent users to further split this already limited power in the power domain, TDMA mitigates this by dedicating the full power of the active PAs to a single user per time slot. Consequently, in the low SNR regime, OMA provides a higher sum rate and more robust performance guarantees for far users, while NOMA becomes superior at high SNR, where the SIC gain offsets the power-sharing loss. This crossover behavior underscores that the preferred multiple access scheme in SWMP is determined by the scenario.
Both NOMA and TDMA use the same total transmit-power budget. The scheduled TDMA user uses its allocated PA power without a NOMA power-domain split; any performance difference therefore does not arise from a larger transmit-power budget for TDMA.

\subsection{Multiple Rooms}

In a more practical configuration, the SWMP system can be deployed across multiple physically connected rooms, with each PA assigned to one room. 
Recent studies have investigated OMA and NOMA performance in single-waveguide multi-PA systems serving users across multiple rooms \cite{cheng2026single}, which confirms the feasibility of establishing LoS links for distributed room users via multiple PAs.
Unlike \cite{cheng2026single}, which considers one user per room, we allow each room to contain several users who experience distinct channel conditions due to spatial layout and environmental obstructions, making the setup naturally compatible with NOMA. Because the rooms are physically separated, inner room interference can be neglected. This allows NOMA to be implemented locally within each room, without cross-room coordination or user grouping. Consequently, the system achieves modular and distributed operation, where identical NOMA modules function independently in different rooms. 

The simulation settings of the SWMP multi-room scenario differ from those of the single-room case in the following respects. Two rooms are physically separated, one PA is deployed per room, and the power allocation is $(\alpha_w,\alpha_s)=(0.6,0.4)$. All other parameters are unchanged.
Figs.~\ref{fig:SWMP}(b) and~\ref{fig:SWMP}(d) show clearly that OMA outperforms NOMA in multiple rooms scenarios. Because each room is served by its own PA and the rooms are isolated, the users sharing a PA sit at comparable distances, so the channel disparity on which NOMA relies is small, while the power is further split in the power domain. Under OMA, the per-slot reconfiguration of the active PA and the absence of intra-room interference from the other user yield a higher sum rate.

\begin{figure*}[htbp]
    \centering
    \includegraphics[width=0.9\linewidth]{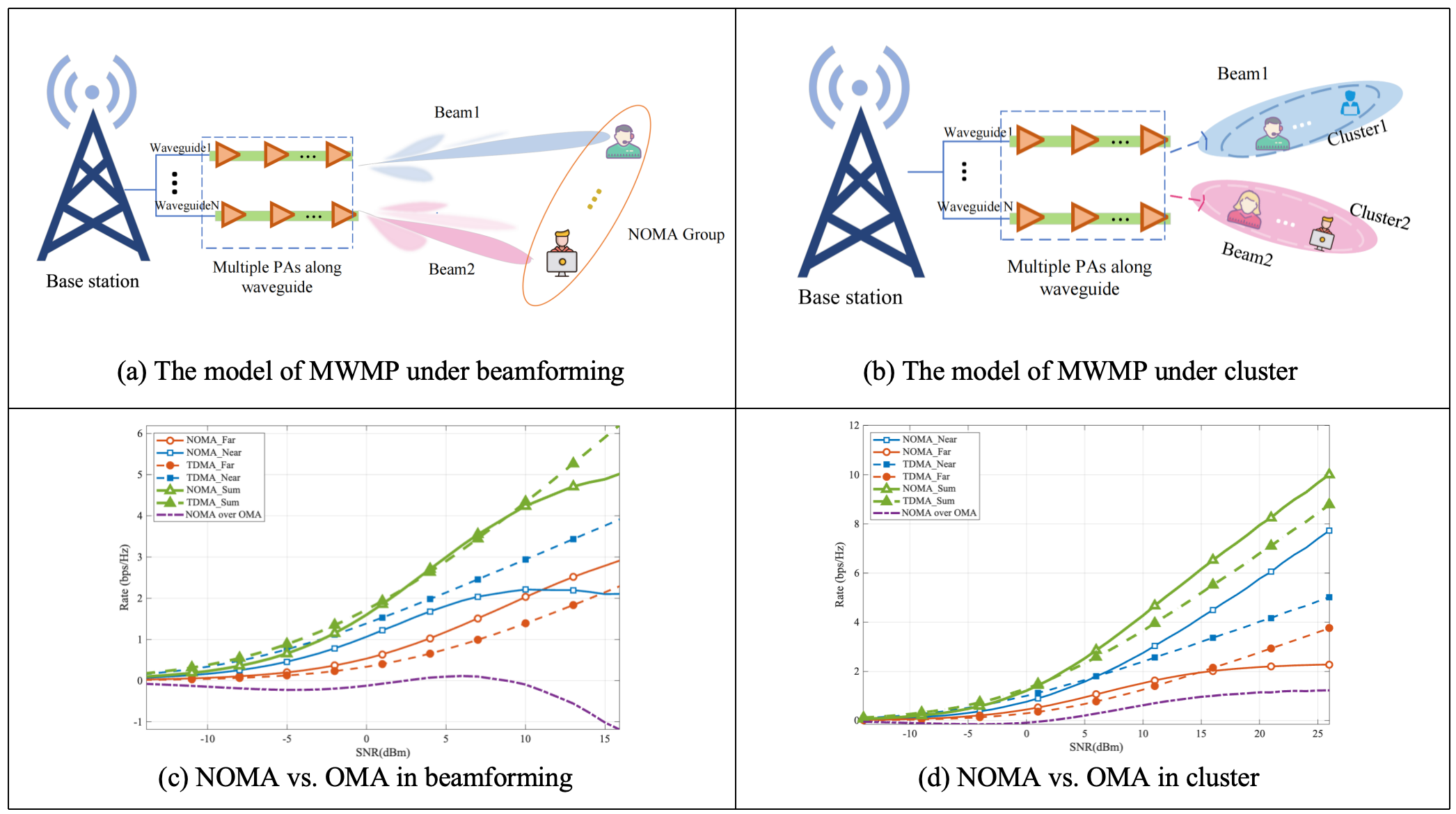}
    \caption{Performance Comparison Between OMA and NOMA in MWMP-Assisted MISO Transmission Under Beamformer-Based and Cluster-Based Structures.}
    \label{fig:MWMP}
\end{figure*}

\section{Multiple-Waveguide Multiple-PA (MWMP)}
In this section, we investigate the design of MWMP antenna-assisted MISO transmission. The MWMP architecture consists of $\mathrm{K}$ waveguides, with multiple PAs placed along each waveguide. Typically, all $\mathrm{K}$ waveguides are controlled by a single base station, and each waveguide can be fed with distinct input signals. As a result, MWMP provides additional degrees of freedom not only in terms of the number of antennas but also in their spatial placement, both of which can be jointly optimized to enhance overall system performance.

MWMP enables waveguide division multiple access, allowing different waveguides to be allocated to distinct users or tasks such as communication and environmental sensing, thereby enhancing flexibility, reducing interference, and supporting integrated sensing and communication. In \cite{ding2025flexible}, the authors demonstrated via simulation that optimizing antenna positions significantly improves achievable rates. In \cite{hu2025sum}, the authors introduced a frequency-dependent waveguide attenuation model and jointly optimizes precoding and antenna placement to maximize the sum rate in NOMA systems.

However, this setup inevitably introduces additional interference at the receiver side. 
The beamformer-based structure and cluster based structure are two benchmark solutions for addressing interference issues in multi-users MISO systems, embodying two distinct design philosophies: signal power maximization and interference cancellation.
These two categeories are separately combined with MWMP to form a new model. In the following subsections, we delve deeper into the design challenges and implementation details of incorporating NOMA and OMA within the MWMP framework.

\subsection{Beamformer-Based Structure}

The beamformer-based structure assigns an individual beamformer to each user, which differs from the cluster-based structure where multiple users share the same beamformer \cite{lv2025beam}. 
Following the principle of multi-antenna NOMA transmission, the beamformer is designed to enhance the desired signal power of each user, while the remaining inter-user interference is handled through power-domain multiplexing and SIC.

In the MWMP architecture, each user receives a composite signal from multiple PAs distributed along different waveguides.
The corresponding beamforming vector is determined by both the channel response and the spatial characteristics introduced by the waveguide-assisted antenna deployment.
For performance evaluation, maximum ratio transmission (MRT) is adopted, where the beamformer of user $\mathrm{u}$ is given by $\mathbf{w}_{u}=\frac{\mathbf{h}_{u}}{\|\mathbf{h}_{u}\|}$, where $\mathbf{h}_{u}$ denotes the channel vector of user $\mathrm{u}$.
This design aligns the transmit beam with the dominant channel direction and maximizes the received signal power.
Although MRT improves the desired signal strength, the beamformer-based MWMP system still suffers from inter-user interference due to the non-orthogonality among different user channels. 
Therefore, the received signal at each user consists of the desired signal, inter-user interference, and additive noise. 
Complete interference elimination requires strict channel orthogonality, which is difficult to achieve in practical MWMP scenarios.

As illustrated in Fig.~\ref{fig:MWMP}(a), two users are simultaneously served by multiple waveguides, and NOMA and OMA are compared under concurrent multi-waveguide transmission. 
For the numerical evaluation, we consider a simplified MWMP configuration with two waveguides, each equipped with one active PA, to facilitate the simulation and performance comparison. This setup captures the essential spatial degrees of freedom of the MWMP architecture while keeping the analysis tractable.
For the MWMP beamformer-based scenario, the simulation parameters are set as $f_c=28$~GHz, $n_{\mathrm{eff}}=1.4$, two waveguides each with one active PA, two users, power allocation $(\alpha_w,\alpha_s)=(0.8,0.2)$, and MRT beamforming.
As shown in Fig.~\ref{fig:MWMP}(c), OMA achieves a higher sum rate in the low-SNR region due to its interference-free transmission. 
However, under the considered simulation parameters, NOMA outperforms OMA once the transmit power exceeds approximately $3$~dBm (equivalently $\rho\approx87$~dB). 
This performance improvement is mainly attributed to the spatial multiplexing gain enabled by simultaneous multi-waveguide transmission. 
With increasing transmit power, SIC allows the near user to suppress the far-user interference, enabling NOMA to overcome the degree-of-freedom loss introduced by time division.

\subsection{Cluster-Based Structure}

In the MWMP model, a cluster-based scheme enables layered communication with spatial isolation, power-domain multiplexing, and time-slot reuse, thereby improving resource efficiency and mitigating inter-cluster interference.
As shown in Fig.~\ref{fig:MWMP}(b), users are grouped into $\mathbf{G}$ clusters. In conventional downlink user-level ZF precoding, the variable $\mathbf{G}$ typically denotes the total number of independent users to be completely isolated.
In this paper, however, to eliminate inter-cluster crosstalk, we focus on achieving cross-cluster zero-interference. Thus, the variable $G$ is re-defined as the total number of clusters. By stacking the representative channel vectors of all clusters into a matrix, we define the equivalent multi-cluster channel matrix as $\mathbf{H}_c=[\mathbf{h}_{c,1}, \dots, \mathbf{h}_{c,G}]^H \in \mathbb{C}^{G \times K}$, where $\mathbf{h}_{c,g}$ is the representative channel of the $g$-th cluster and $K$ is the number of waveguides. The representative channel can be obtained, for example, as the channel of the user with the strongest channel gain or as the centroid of the cluster channels. Under this notation, the cluster-level downlink ZF precoding matrix is given by $\mathbf{W} = \mathbf{H}_c^H(\mathbf{H}_c \mathbf{H}_c^H)^{-1}$, which enforces zero inter-cluster interference at the representative users, i.e., $\mathbf{H}_c \mathbf{W} = \mathbf{I}_G$, provided that $K \ge G$ and $\mathbf{H}_c$ is full row rank. It is worth noting that this design only guarantees zero inter-cluster interference for the representative channels; other users in the same cluster may still experience residual inter-cluster leakage unless their channels are approximately collinear with the representative channel.
To handle the remaining intra-cluster multi-user interference, we deploy two distinct multi-access strategies within each cluster, NOMA combined with SIC and TDMA, to thoroughly investigate which multiplexing technique yields a higher user transmission rate.
To better present the comparison results under this cluster-level framework, we select a single cluster for performance evaluation.

The cluster-based scenario shares the same frequency, effective index, PA height, waveguide count, power allocation, and Monte Carlo count as the beamformer-based case, but uses 4~users grouped into $G=2$ clusters (2~users per cluster), with cluster-level ZF precoding replacing MRT; only one cluster is selected for performance evaluation.
From Fig.~\ref{fig:MWMP}(d), TDMA achieves a slightly higher cluster sum rate than NOMA in the low-SNR regime. However, a crossover occurs at approximately $2$~dBm (equivalently $\rho\approx86$~dB), beyond which NOMA consistently outperforms TDMA, and the performance gap further increases with SNR.
For the near user, SIC effectively removes intra-cluster interference, allowing the NOMA rate to exceed that of TDMA, which suffers from a $50\%$ loss in degrees of freedom due to time sharing. Although the far-user rate gradually saturates at high SNR because of power-domain interference, the continuous growth of the near-user rate dominates the overall system performance. Consequently, the NOMA-based cluster achieves a higher sum rate, demonstrating the benefit of integrating power-domain NOMA into the cluster-level MWMP architecture.

This gain admits a closed-form limit. Let $g_s=|h_s|^2$ and $g_w=|h_w|^2$ denote the post-precoding channel gains of the strong and weak users. As $\rho\to\infty$, the weak user's SINR saturates at $\alpha_w/\alpha_s$, hence $R_w\to\log_2(1/\alpha_s)$, while the strong user achieves $\log_2(1+\rho\alpha_sg_s)$. For TDMA the two users obtain $\tfrac12\log_2(1+\rho g_s)$ and $\tfrac12\log_2(1+\rho g_w)$. The power allocation cancels, and the sum-rate gap tends to $\tfrac12\log_2(g_s/g_w)$, which is positive whenever $g_s>g_w$, i.e., whenever the cluster contains any channel disparity. This explains why the crossover is governed by the channel gains rather than by the choice of $\alpha_s$.
The results above assume perfect SIC and perfect CSI. With a residual interference factor $\kappa$, the strong user's post-SIC SINR becomes $\rho\alpha_sg_s/(\kappa\rho\alpha_wg_s+1)$. For $\kappa\leq-30$~dB the crossover moves by less than $1$~dB, whereas at $\kappa=-20$~dB the NOMA advantage largely disappears within the illustrated range. NOMA also improves fairness: at $\rho\approx85$~dB the Jain index of the cluster-based system is $0.87$ for NOMA versus $0.80$ for TDMA, although the far user's rate is lower.

This paper has reviewed different PA-assisted system architectures, including SWSP, SWMP, and MWMP. 
The SWSP architecture offers a simple implementation with dynamic blockage mitigation but supports only a limited number of users. 
The SWMP architecture provides a balance between deployment flexibility and system performance, while MWMP further improves coverage and scalability through multiple waveguides.

Simulation results show that the preferred multiple access scheme depends on the SNR and the deployment scenario. In the low-SNR regime, OMA outperforms NOMA in all considered architectures, because the noise floor limits the benefit of multi-user decoding. In the high-SNR regime, NOMA becomes advantageous in single-room SWSP, single-room SWMP, and both MWMP configurations, where the SIC gain and spatial multiplexing gain outweigh the time-sharing loss of TDMA. In multi-room SWSP and SWMP, OMA remains the better choice across the entire SNR range, because the per-slot reconfiguration gain of TDMA proves more valuable than the power-domain multiplexing gain of NOMA. Therefore, NOMA is an attractive option when high SNR and favorable channel disparity are present, while OMA remains preferable in low-SNR and multi-room deployments. These findings reveal that the selection between NOMA and OMA in PA systems is governed by the competition among reconfiguration gain, power-sharing loss, and spatial multiplexing gain.

\begin{table}[htbp]                                             \centering                                                   \caption{Performance Comparison Between NOMA and OMA}        \label{tab:Simulation}                                       \newcolumntype{L}{>{\RaggedRight\arraybackslash}X}           \begin{tabularx}{\columnwidth}{lLL}                              \toprule                                                      \textbf{Scenario} & \textbf{Low SNR} & \textbf{High          SNR} \\                                                      \midrule                                                     Single-room SWSP       & OMA  & NOMA \\                       Multiroom SWSP         & OMA  & OMA  \\                      Single-room SWMP       & OMA  & NOMA \\                      Multiroom SWMP         & OMA  & OMA  \\                      Beamforming-based MWMP & OMA  & NOMA \\                      Clustering-based MWMP  & OMA  & NOMA \\                      \bottomrule                                             \end{tabularx}                                           \end{table} 

\section{Open Challenges}

Although this paper presents a preliminary study of the MWMP architecture, several challenges remain to be addressed. The present comparison is also limited in scale: it considers two users per room, two waveguides with one active PA each, a single cluster, and MRT as the only beamformer, so the reported gains should be read as lower bounds for larger deployments; extending the analysis to larger user groups, imperfect CSI, and alternative precoders remains open.
Efficient algorithms for joint antenna placement and power allocation are required to solve the associated non-convex optimization problems. 
Antenna selection and activation strategies should also be developed for dynamic multi-user environments.
In addition, practical implementation requires robust channel estimation, low-loss and flexible waveguide designs, and efficient coupling mechanisms. 
Future research should further investigate interference management across multiple waveguides, low-latency control for mobile users, and the integration of MWMP with emerging 6G technologies such as massive MIMO and integrated sensing and communication.

\bibliographystyle{IEEEtran}
\bibliography{ref}

\end{document}